\documentclass[a4paper]{article}

\usepackage{amsmath}
\usepackage{amssymb}
\usepackage{graphicx}
\usepackage{amsthm} 
\usepackage{amsfonts}
\usepackage{mathrsfs}
\usepackage{enumerate}
\usepackage{verbatim}
\usepackage{makecell}

\usepackage{tikz}
\usetikzlibrary{positioning,  matrix}

\usepackage[round]{natbib}
\usepackage{setspace} 
\newcommand{\E}{\mathbb{E}}

\renewcommand{\P}{\mathbb{P}}

\newcommand{\probspace}{(S, \Sigma, \mathbb{P})}

\theoremstyle{plain}
\newtheorem{proposition}{Proposition} 

\theoremstyle{plain}
\newtheorem{lemma}{Lemma}  

\theoremstyle{remark}

\newcommand{\bone}{\mathbf{1}}

\DeclareMathOperator*{\avecol}{avecol}
\DeclareMathOperator*{\ncol}{ncol}

\newcounter{listitemi}

\begin{document}







\author{
  Alan Grafen\thanks{Corresponding author.}\\
  Department of Biology, University of Oxford, United Kingdom\\
  \texttt{alan.grafen@biology.ox.ac.uk}
  \and
  Charles J. K. Batty\\
  St John's College, University of Oxford, United Kingdom
}


\title{A new definition of biological fitness}









\maketitle

\abstract{Many biologically intuitive ideas are given mathematical articulation with a new very abstract definition that matches the level at which biologists commonly use the term \emph{fitness}. The informal notion of `expected limiting fraction of the gene pool' is operationalised by finding a way to implement what is here called the `core property of fitness', that an individual's fitness in a given period equals the expectation of the sum of that individual's shares of the fitnesses of its possibly surviving self and of any offspring in the next period. A boundedly finite population in discrete time is modelled in a Markov process whose state belongs to an arbitrary set capable of containing information about population structure, environmental variables, information about individuals including genotypes and information about connections between individuals: but none of this needs to be articulated to define fitness. Only the ancestral connections from one period to the next require to be made explicit, as only they are needed to implement the core property. A scrambling condition is needed to ensure that the population is a single inter-breeding population. The argument employs `rectangular stochastic matrices' to allow results from the theory of weak ergodicity to be applied to a population whose size changes over time. The new concept is callsed `pedigree fitness'.}

\noindent
Orcid ID: AG: 0000-0002-1843-6457, CJKB: 0000-0002-6168-5475

\noindent
Version of \today

\noindent
\noindent

\vspace{10pt}

\noindent\textbf{Acknowledgments}: The authors are grateful to Prof.\@ Stu West and to an anonymous referee for useful comments on an earlier version the manuscript, and to Prof.\@ Sam Cohen for advice about conditional expectations. Substantial progress on this aspect of the formal Darwinism project was made during AG's year of sabbatical leave in 2022-2023 from the Biology Department of the University of Oxford. 

\newpage



\section{Introduction}

The glossary that introduces an early important work on life-history theory contains a tongue-in-cheek definition of a central concept:
\begin{quotation}
\noindent\emph{Fitness}: Something everyone understands but no one can define precisely. \cite[][page 4]{Stearns/1976}
\end{quotation}
The current work suggests a highly abstract definition of fitness that may allow us to explain why many biologists understand it, for the principle underlying the definition is extremely simple. The \emph{core property of fitness} is that the fitness of one individual at one time equals the expectation of the sum in the next period of its own fitness (which equals zero if and when the individual does not survive to the next period) and its shares of the fitnesses of any new offspring it produces into the next period. The `expectation' is over all possible futures weighted by their probability distribution, and so a significant combination of knowledge and assumption is required. The core property of fitness was used by \citet{Williams/1966-AmNat} and many others later as a property of fitness --- the difference here is that we use the core property to show the existence and uniqueness of the quantity `fitness'.

Stearn's noted difficulty in precise definition is also easily understood from the current work, as implementing the underlying principle at a suitably general level involves very abstract mathematics. We provide mathematical definition and proofs of existence and uniqueness of `pedigree fitness' under satisfyingly weak conditions: whether biologists should accept this as their natural definition of fitness will depend on the outcome of future work. Mathematical population geneticists \citep[][is an authoritative source]{Ewens/2004} define fitness components such as fertility and survival as parameters of models, and do not recognise the existence of an individual-level quantity that brings together individual properties into a single measure of an individual's evolutionary success. The new definition is a candidate for such a quantity, though note that it defines the quantity for each individual \emph{at each point of time}, and not as a single tombstone summary of a life's contribution. Indeed, pedigree fitness measures the \emph{future} contribution of an individual, and does not include offspring already produced.

The monumental  \citet{Walsh/Lynch/2018} also gives the quotation from Stearns, and considers the theoretical relationships often proposed for fitness (Chapter 6) and the methods of measurement in univariate (Chapter 29) and multivariate (Chapter 30) situations. Considering the new definition in all these contexts is an interesting challenge, and about the empirical side we make here only the following point. The different empirical measures discussed by Walsh and Lynch may perhaps one day be understood as an attempt, in any given study, to come to an approximate measurement with available data that will match the new theoretical definition as well as possible.

The glaring difficulty in implementing the underlying principle is that it defines fitnesses in period $t$ in terms of fitnesses in period $t+1$. But these must, by the same token, be defined in terms of fitnesses in period $t+2$, and taming this recursion \citep[already noted by][]{Price/Smith/1972} is the chief requirement in the mathematical development. This recursion has been confronted in previous models, where the issue is how to improve on simply counting descendants (including surviving self as well as offspring). \citet{Fisher/1930ed1} began a tradition of calculating \emph{reproductive value}, which is usually defined in a simple model of the future, rather than a full model of the future. The simplification is to give each offspring a value corresponding only to some broad category to which it belongs, and not recognising its full individuality, but this does succeed in giving some measure of appropriate weighting to future individuals. In his age-structured model (used for his fundamental theorem) Fisher derived age-based weights in a model \emph{without genetics}, and then used them in place of the future fitnesses needed to define fitness for an individual at a given moment in a model \emph{with genetics}. In this case, he gave appropriate weights to survivors of each different age against newborns.  \citet{Fisher/1930ed1} also employed reproductive value in his sex ratio model, where again he defined reproductive value, in this case for the two sexes, without considering genotypes, and here he never introduced genetics: he simply assumed that the fitness defined for individuals using these reproductive values in the place of future fitnesses would be maximised. Life history theory, inaugurated by \citet{Williams/1966-AmNat},  generally worked with age-structured models following Fisher, and then adopted his sex-ratio-model device of assuming that individuals would act to maximise their individual fitness as defined in the genetics-free model. In this work, we recognise full individuality and don't just give a valuation to broad categories of future individuals.

The underlying principle is, thus, about \emph{individuals} and their survivorship and their offspring, and the model to be introduced below will deal with individuals that are entirely unaggregated, pursuing and developing the individual focus introduced by \citet{Price/1970}. This will have the advantage that individual differences in geography, microclimate, social relationships and knowledge can also be accommodated, as discussed further below. \citet{Barton/Etheridge/2011} have already implemented a similar recursion, in what they call reproductive value, but individuals in their model had a genotype but no other properties.

The mathematical derivation of pedigree fitness is given in Section~\ref{sec-model}, along with proofs of existence and uniqueness. A biological interpretation of these results is made in Section~\ref{sec-bio-interp}. Section~\ref{sec-sex} considers the difference between sexual and asexual reproduction in the workings of the model, while Section~\ref{sec-shortening} exposes a further generalisation, in which the duration of the time steps of the stochastic process is shortened. The limitations of the argument, but also their notable paucity, are then discussed in Section~\ref{sec-limits}, along with other technical points about the model. Section~\ref{sec-discussion} considers what has been learnt and next steps.
 
\section{The mathematical derivation}
\label{sec-model}

The topic of the model is how the expected ancestry shares of a population develop over time in a stochastic process, especially the limit of the expected shares of the members of a population as we evaluate those shares in more and more distant periods. The mathematical derivation will be presented in very formal terms, as the level of abstraction is a major point of the argument, specifically that we say almost nothing about the population state except that it contains information about the current population size and constitutes a Markov process over discrete time. It is left open that a great deal of other information may be contained in the population state, but the results here proceed regardless. The other key variable is the ancestry matrix, which shows how the ancestry of each of the individuals in a later period (they form the columns of the matrix) is partitioned between the members of the population in the preceding period (the rows). The ancestry matrix is non-negative and each column sums to $1$. As the population size may vary, these matrices are in general rectangular.  \citet{Barton/Etheridge/2011} have previously employed individual-based matrices in a similar context, but in a population of fixed size so the matrices were square, and in which only the genotypes of individuals were tracked over the pedigree so the population state consisted only of the genotypes. The nub of the two propositions below can be regarded as providing Perron-Frobenius type results about the products of random sequences of conformal rectangular matrices.

\begin{figure}
\includegraphics[scale=0.15]{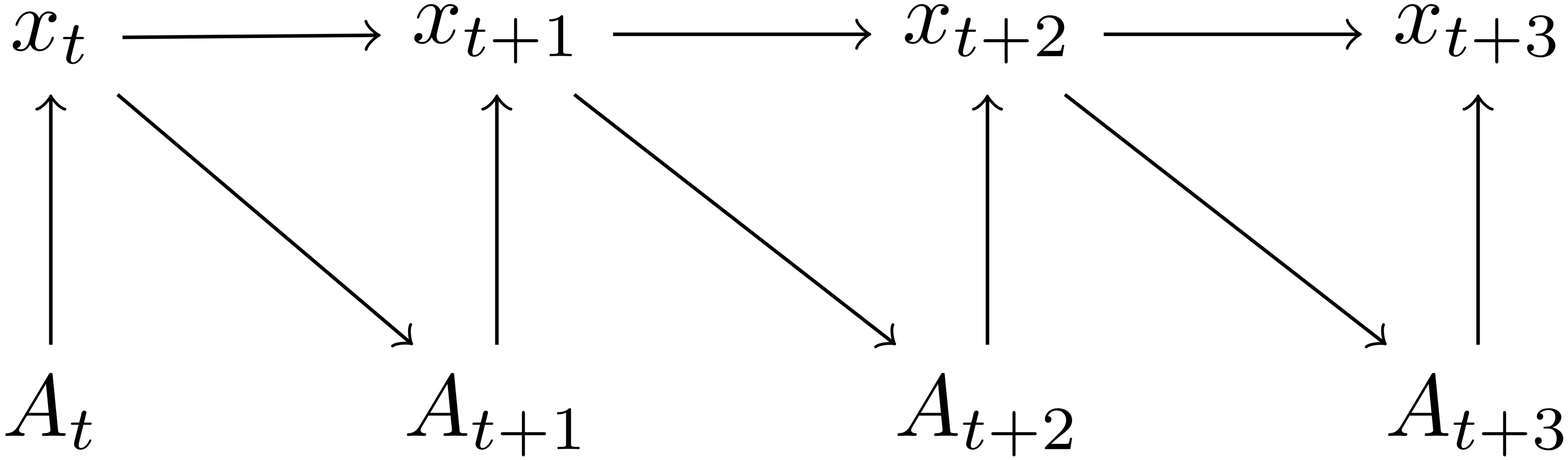}
\caption{A directed acyclic `causal' graph of the dependencies in the stochastic process, where the arrows denote causal connections. Variables unconnected by an arrow are conditionally independent. Thus $(x_t)_t$ and $(x_t,A_t)_t$ are both Markov processes, as is $(x_t,A_{t+1})_t$. The interpretation is that $x_t$ represents the state of the population in period $t$, and $A_{t+1}$ represents the `ancestry matrix' that links individuals in the population at $t+1$ back to their ancestors in period $t$. $A_{t+1}$ is thus an $n_t\times n_{t+1}$ non-negative real matrix each of whose columns sums to one. The matrices are conformal for multiplication and note that the product $A_{t+1}A_{t+2}\dots A_T$ depends on $x_t$ and not on $A_t$, nor any events prior to $t$.}
\label{fig-Bayesian}
\end{figure}

Two figures provide some motivation for the propositions and arguments. A directed acyclic `causal' graph in Figure~\ref{fig-Bayesian} shows the dependencies assumed between the population states and ancestry matrices over time. Both the population state on its own, and the population state together with the ancestry matrix, will be defined as Markov processes below, in keeping with the figure. The paths of the cumulating products in Figure~\ref{fig-branches} illustrate that \emph{almost} every fixed path results in a matrix with equal columns, but that the value of that limiting column will generally be different on the different paths. The mathematical arguments do not depend on the figures.

In order to deal with ancestry matrices, we first define a `rectangular stochastic matrix' as a non-negative matrix each of whose columns sum to one. Note we define here the \emph{column} sums of a stochastic rectangular matrix to equal $1$, whereas the literature on weak ergodicity generally has rows summing to $1$.

Definitions and results from the literature on Markov processes will be used, but it is necessary to adapt them to the rectangular case. Fortunately, the work of \cite{Hajnal/1958} is expressed in such a way that enough of the definitions, results and proofs can be understood word for word and symbol for symbol as applying not only to stochastic matrices but also to rectangular stochastic matrices, simply inserting the word `rectangular' before `stochastic matrix' and `stochastic matrices', and before that the word `conformal' will sometimes be needed. For proofs in these cases, we simply refer to Hajnal.

We now define functions from Hajnal that express the smallest amount of shared ancestry over all the pairs of individuals in the population, and how equal the columns are.

\noindent
\emph{Definition of $\lambda$ \citep[][eqn~(5)]{Hajnal/1958}} 
Let $\lambda$ denote the following property for a rectangular stochastic matrix $A$ that links the population in two different periods:
\begin{align*}
\lambda(A)\;:=\; \min_{j,k}{\sum_i{\min(A_{ij},A_{ik})}} \,.
\end{align*}
The minimum possible value is $\lambda=0$, when at least one pair of later individuals share no ancestry as assessed in the earlier period, while the maximum value is $\lambda=1$, implying that all columns are equal and so every descendant has exactly the same distribution of ancestry in the previous population. Thus, $0\le\lambda(A)\le 1$. \cite{Hajnal/1958} introduced the term `scrambling' to mean that $\lambda>0$. 

\emph{Definition of $\rho$ \citep[][eqn~(12)]{Hajnal/1958}}. If $A$ is a rectangular stochastic matrix, then let $\rho(A)$ equal the maximum range over the rows of $A$, formally
\begin{align*}
\rho(A)\;=\;\max_i{\max_{j,k}{| A_{ij}-A_{ik} |}}.
\end{align*}
Then $\rho(A)$ is an absolute value and $0 \le \rho(A) \le 1$, as the maximum magnitude of a difference between two values each between $0$ and $1$ is itself $1$.

\noindent\emph{Definition of $\bone$}.  $\bone$ will represent a real (column) vector each of whose elements equals $1$. The dimension is unspecified here, and will be given in the text if it is not dictated by the requirements of matrix multiplication. $\bone^T$ will denote the transpose: note that $T$ will also denote a period, but that use will never occur in a superscript.

\noindent\emph{Definition of $\ncol$ and $\avecol$}. Given rectangular stochastic matrices $A$ and $B$ that are conformal for multiplication $A B$, let $\ncol(A)$ denote the number of columns of $A$, and let $\avecol(A)$ denote a vector equal to the average of the columns of $A$. Note that $\avecol(A B)\;=\; A B \bone/\ncol(B)\;=\;A \avecol(B)$.

We summarise our conclusions so far, and state some results from Hajnal, in a lemma for ease of reference.
\begin{lemma}
\label{lemma:Hajnal}
Let $A$ and $B$ be rectangular stochastic matrices that are conformal for multiplication $A B$. Then
\begin{enumerate}
\item\label{haj-part-lambda-bounds} $0\le \lambda(A) \le 1$ (see above)
\item\label{haj-part-rho-bounds} $0\le \rho(A) \le 1$ (see above)
\item\label{haj-part-scramble} $\lambda(A B) \ge \lambda(A)$ (\citet[][Lemma~1]{Hajnal/1958})
\item\label{haj-part-range} $\rho(A B)\le (1-\lambda(B)) \rho(A)$ (\citet[][Lemma~3]{Hajnal/1958})
\item\label{haj-avecol} $\avecol(A B)\;=\; A \avecol(B)$ (see above)
\end{enumerate}
\end{lemma}

The main object of study is now introduced.  In accordance with standard notation for a probability space $(S,\Sigma,\P)$, we shall use the notation $\E$ for the expectation of random variables (when they  exist).   For conditional probabilities and expectations, we use the standard notation $\P\{\cdot | \cdot\}$, where the first entry is an event and the second is either another event or a random variable, and $\E[\cdot | \cdot]$ where the first entry is a random variable and the second entry is either another event or a number of random variables. The terminology `transition kernel' is drawn from \citet{Kallenberg/2002}.

\noindent\emph{Definition} An `abstract finite population model in discrete time' is a stochastic process that consists of
\begin{enumerate}
\item a measurable space $(X,\Xi)$ representing the state of the population with typical element $x_t\in X$ in period $t$,
\item a function $n\colon X\to \{1,2,3,...,n_{\max}\}$ representing the population size in a given state as $n_t:=n(x_t)$, noting the lower ($1$) and upper ($n_{\max}$) bounds to population size,
\item  the measurable space $(\tilde{X},\tilde{\Xi})$,  representing the set of rectangular stochastic matrices, with dimensions between 1 and $n_{\max}$,  with the natural (Borel) measure,
\item the transition kernels representing the dependencies shown in Figure~\ref{fig-Bayesian}, which are functions $(f_t)_{t=1,2,3\dots}$ with $f_t\colon X\times (\Xi\times\tilde{\Xi})\to [0,1]$ where $\Xi\times\tilde{\Xi}$ denotes the product sigma-algebra over the measurable spaces $X$ and $\tilde{X}$.
\item a probability space $(S,\Sigma,\P)$ and a pair of Markov processes $(x_t\in X)_{t=1,2,3\dots}$ and $(x_t\in X,A_t\in \tilde{X})_{t=1,2,3\dots}$ on that space, where we use $\P_{x_t}$, for example, to denote the marginal measure over $x_t$,
\setcounter{listitemi}{\value{enumi}}
\end{enumerate}
\noindent 
satisfying the following properties:
\begin{enumerate}
\setcounter{enumi}{\value{listitemi}}
\item[6.] For $x\in X, C_1\in \Xi,C_2\in \Xi, D_1\in \tilde{\Xi},D_2\in \tilde{\Xi}$, with $C_1\cap C_2=\emptyset, D_1\cap D_2 = \emptyset$,
\begin{align*}
 f_t(x, X\times\tilde{X}) & \;=\; 1, \\
 f_t(x, C_1\times D_1) &\; \ge 0, \\
 f_t(x, (C_1 \cup C_2) \times D_1) & \;=\;  f_t(x, C_1 \times D_1) +  f_t(x, C_2 \times D_1), \\
 f_t(x, C_1 \times (D_1\cup D_2)) & \;=\;  f_t(x, C_1 \times D_1) +  f_t(x, C_1 \times D_2) \,.
\end{align*}

\item[7.] The Markov processes $(x_t)_{t=1,2,3\dots}$ and $(x_t,A_t)_{t=1,2,3\dots}$ are defined for $C\in \Xi$, $D\in \tilde{\Xi}$, by,
\begin{align*}
\P\{x_{t+1} \in C\,|\,x_t\,\} & \;=\; f_t(x_t,C\times \tilde{X}) \\
\P\{(x_{t+1},A_{t+1}) \in C\times D\,|\,x_t, A_t\,\} & \;=\; \P\{(x_{t+1},A_{t+1}) \in C\times D\,|\,x_t\,\}  \;=\; f_t(x_t,C\times D) \,,
\end{align*}
where $A_{t+1}$ is an $n_t\times n_{t+1}$ rectangular stochastic matrix.
\end{enumerate}

We remark that the definitions are modified from the standard definition of a `transition kernel' \citep[see][equation (3) of Chapter 8]{Kallenberg/2002}, and that the functions $(f_t)_t$ can be regarded as `extended transition kernels', where the extension is to determine two nested Markov processes rather than just one.

Further properties of the model are now given.   The first matrix $A_1$ is never used, although in some cases the distribution of $A_1$ will be implied by an assumption of time-invariance. The `homogeneous' version of the model will assume that $f_t=f$ for some $f$ and all $t$. We will sometimes assume that $\P$ is time-invariant with period $k\ge 1$, which will mean that the probability of an event defined by periods $t_1$, $t_2$, $t_3$, ...,   is the same as the probability for the same event defined for periods $N k + t_1$, $N k + t_2$, $N k + t_3$,..., for every positive integer $N$. With such time-invariance, the notation $\P_x$ will be used to denote the probability measure that is the average over the measures $(\P_{x_i})_{i=1,2,3\dots k}$: this is the measure representing the occurrence of population states over a long period. The lower bound to population size effectively assumes that the $f_t$ are such that $\P\{\,n_T=0\,|\,x_t\,\}\;=\;0$ for $T\ge t$.

The definition of the basic model does not follow the usual definition of a Markov process entirely straightforwardly. Instead of a transition kernel \citep[\emph{sensu}][]{Kallenberg/2002} that maps from a set to a space of sigma-algebras over the same set, we map from $X$ to a distribution over a larger space $X\times\tilde{X}$. The model defines two parallel nested Markov processes $(x_t)_t$ and $(x_t,A_t)_t$. They are parallel because they are defined on the same measure space and have the same time index $t$. They are nested because one state $x_t$ is part of the other state $(x_t,A_t)$. These processes allow us to articulate a `staged structuring', in which the inner state $x_t$ produces the next period's value $x_{t+1}$ in two stages. $x_t$ determines the distribution of $A_{t+1}$, and $(x_t,A_{t+1})$ jointly determines the distribution of $x_{t+1}$. This is a formal way to represent the (in)dependencies shown in Figure~\ref{fig-Bayesian}, and in particular the articulation does not require that one stage occurs before the other -- it is precisely the (in)dependence in the figure that matter.

The biological motivation for the parallel nested Markov processes is that to invoke the Markov property that $A_{t+1}$ depends on the state at $t$, but conditional on the state at $t$ is independent of all previous events, we must have $A_{t+1}$ as part of \emph{some} Markov process. On the other hand, invoking the Markov property for the process $(x_t,A_t)_t$ allows $A_{t+1}$ to depend on $A_t$ and therefore on the population size in period $t-1$, because that is the number of rows of $A_t$. The nested processes allow us to invoke the `stronger Markov property' that the distribution of $A_{t+1}$, and also the distribution of $A_{t+1}A_{t+2}\dots A_T$ for some $T>t$, depend on $x_t$ and not on $A_t$, and conditionally on $x_t$ are independent of all events in period $t-1$ and before.

It is necessary to explain a complication in the use of conditional expectations. Conditional expectations are often defined as projections in a Hilbert space \citep[e.g.][]{Kallenberg/2002}, and are usually defined for a single real variable only. \citet{Scalora/1961} extended the definition to random variables taking values in a Banach space, which allows us to have vectors and matrices inside conditional expectations both as expectands and to be conditioned on. Note that Scalora requires `strong measurability' to prove existence for a `strong conditional expectation': but here we apply the result to $\mathbb{R}^{n_{\max}}$, which is already a separable space and so we can neglect the strong-weak distinction. The complication, for which we can find no antecedent, is that the dimension of the vectors and matrices may itself be random, simply because the population size is random, and the vectors represent properties of population members. We avoid averaging over vectors or matrices with different dimensions by requiring that the dimension of the expectand is measurable with respect to the sigma-algebra on which the expectation is conditioned. The existence of conditional expectations with random dimensions is shown by extending a vector to dimension $n_{\max}$ with zero values, and the same for each dimension of a matrix. This has no effect on the calculations in the `active' top-left part of the matrix calculations and always leaves zeroes in the `inactive' part of the result. The existence with these `extended' versions follows from the standard theory already cited, and we can then reduce back to the original version by dropping the inactive part of the result of the expectation. \citet{Scalora/1961} proves existence and also the chain rule \citep[for that term, see e.g.\@ Theorem 6.1 of][]{Kallenberg/2002}, also called the `tower property', which is used below. The device of extending to use standard theory and then truncating to return to the original forms will be needed again to cope with the random dimension in another context.

To simplify the proofs, we introduce a probability measure $\P^{t,x}$ and an expectation $\E^{t,x}$, for $t=1,2,3\dots$, $x\in X$, that are defined for $\P$-measurable functions on $(S, \Sigma)$ that involve events in period $t$ and later. The definition of the arbitrary finite population model allows us to define an arbitrary initial condition, and $\P^{1,x}$ is simply the measure over $\probspace$ that follows from assuming that the initial measure places probability one on $x$. For higher values of $t$, we suppose that $\P_{x_t}$ places probability $1$ on $x$, and we rely on the stronger Markov property to ensure that this still allows the definition to yield probabilities for all events in period $t$ and after. The expectation $\E^{t,x}$, for random variables at and after period $t$, is that associated with $\P^{t,x}$. The purpose of introducing this notation is to simplify arguments in the proofs, in which we can now argue for each $x_t$ at a time by using the measure $\P^{t,x}$. The very similar conditional expectation $\P\{\,\cdot\, |\, x_t\,\}$ would require real and integer variables in the argument to be defined as measurable functions instead of simple reals and integers, introducing unnecessary complication. Note that the scrambling conditions are defined in terms of $\P^{t,x}$, and must therefore hold for all $x$ and not merely for $\P$-almost all $x$, and that using $\P^{t,x}$ instead of $\P\{\,\cdot\,|\,x_t\,\}$ also implies that whether the conditions are met or not depends only on the transition kernels $(f_t)_t$ and not on the initial measure over $X$ in period $1$.

We will now prove two propositions with slightly different assumptions. The first allows the Markov processes to be heterogeneous but requires a stronger scrambling condition. The second requires homogeneous Markov processes, time-invariance of the process, and a weaker scrambling condition. Both propositions show that a unique random variable exists with the required properties of fitness, and the second proposition also shows that fitness depends on the state $x_t$, and not otherwise on time itself. In these propositions, we shall use the notation
$$
B_{t,T} := A_{t+1} A_{t+2} \dots A_T, \qquad 1 \le t < T.
$$

\begin{proposition}
\label{proposition:defining-fitness-weak-ergodicity}
In the abstract finite population model with Markov processes $(x_t)_{t=1,2,3\dots}$ and $(x_t,A_t)_{t=1,2,3\dots}$ on a measure space $(S,\Sigma,\P)$, assume that the sequence of random products $(B_{t,T})$ satisfies the `strong scrambling condition' that for some $r>0$,
\begin{align*}
\lim_{T\to\infty}{\P^{t,x}\{ \,\lambda(B_{t,T})\;\ge\; r   \,\} } \;=\;1,\qquad x\in X, \; t=1,2,3\dots \,.
\end{align*}
Then there exists a unique sequence of random variables $(\phi_t)_{t=1,2,3\dots}$ on $(S,\Sigma,\P)$ satisfying for each $t$ (i) $\phi_t$ is a non-negative vector of dimension $n_t$, (ii) the sum of the elements of $\phi_t$ equals $1$, and (iii) $\phi_t\;=\;\E[\,A_{t+1} \phi_{t+1}\,|\,x_t\,]$.
\end{proposition}

\begin{proof}
The proof of existence proceeds by showing that $\lim_{T\to\infty} B_{t,T}$ has equal columns with $\P^{t,x}$-probability $1$ for each $x$ and $t$, and therefore with $\P$-probability 1, and defines $\phi_t$ as the expectation of that column conditional on $x_t$.

We begin by noting that the $B_{t,T}$ have the same number ($n_t$) of rows for all $T>t$, and that each element of a row in $B_{t,T+1}$ equals a convex combination of the elements of the corresponding row in $B_{t,T}$, where the convex combinations are the columns of $B_{T,T+1}=A_{T+1}$. It follows that the maximum (respectively, minimum) of a given row is non-increasing (respectively, non-decreasing) as $T$ increases. Equivalently, the columns of $B_{t,T}$ are bounded by the columns of row-wise minima and row-wise maxima, and the bounds for $B_{t,T+1}$ are contained within the bounds for $B_{t,T}$ (which we call `the nested bounds property'). We proceed to show that the scrambling condition is enough to ensure that the upper and lower column bounds approach each other arbitrarily closely as $T$ increases, and in that sense the columns of $B_{t,T}$ become arbitrarily close as $T$ increases. The average of the columns approaches the same limit as the upper and lower column bounds do.

The next step is to establish that the scrambling condition implies that there exists $r>0$ such that, with $\P^{t,x}$-probability $1-c$, for arbitrarily small $c>0$, there is a sequence of epochs $T_n, \,0\le n <\infty$, such that $T_0=t$, $T_{n+1}>T_n$, and for each $n$, $\lambda(B_{T_n, T_{n+1}})\ge r>0$. The scrambling condition straightforwardly provides that we can choose a $c>0$ such that (1) there exists a $T_1$ such that with $\P^{t,x}$-probability at least $1-c.2^{-1}$, $\lambda(B_{t,T_1})\ge r$, (2) there exists a $T_2>T_1$ such that with $\P^{t,x}$-probability at least $1-c.2^{-2}$, $\lambda(B_{T_1,T_2})\ge r$, and then by recursion, for each $n\ge2$, there exists $T_{n+1}>T_n$ such that $\lambda(B_{T_n, T_{n+1}})\ge r$ with $\P^{t,x}$-probability at least $1-c.2^{-(n+1)}$.   It follows that, with $\P^{t,x}$-probability at least $1-c$, $T_n$ can be chosen so that $\lambda(B_{T_n, T_{n+1}})\ge r$ for all $n$. Part~\ref{haj-part-range} of Lemma~\ref{lemma:Hajnal} shows that
\begin{align}
\label{eqn-hajnalPF}
 \rho(B_{t,T_{n+1}})\;\le\; (1-\lambda(B_{T_n, T_{n+1}})) \rho(B_{t,T_n}).
\end{align}
It follows that, for any $t>0$ and with $\P^{t,x}$-probability at least $1-c$,
\begin{align*}
\lim_{n\to\infty}{ \rho(B_{t,T_n})} & \;\le\; \lim_{n\to\infty}{\prod_{\nu=0}^{n-1}{(1-\lambda(B_{T_\nu,T_{\nu+1}}))}}\;\le  \lim_{n\to\infty}{(1-r)^n }\;=\; 0. 
\end{align*}
Then the monotonicity of the sequence $(\rho(B_{t,T}))_{T>t}$ with fixed $t$ shown by equation~(\ref{eqn-hajnalPF}) implies that
$$
 \lim_{T\to\infty}{ \rho(B_{t,T})}  \;=\; 0 \,,
 $$
 with $\P^{t,x}$-probability at least $1-c$ for arbitrary $c>0$, and therefore also with $\P^{t,x}$-probability 1. Moreover we can conclude that the columns of $B_{t,T}$ approach a common limit, and therefore $\avecol(B_{t,T})$ approaches a limit, as $T\to \infty$.  Furthermore, these outcomes occur for all $t\ge1$ and each $x\in X$. The $\P^{t,x}$-probabiility $1$ for all $x$ and $t$ implies that the sequence converges with $\P$-probability $1$ for each $t$. Thus, we note that $B_{t,T}$ and therefore $\avecol{B_{t,T}}$ are $\P$-measurable functions, and recall that the pointwise limit of measurable functions is itself measurable. Thus, we may define $(u_t)_{t=1,2,3,\dots}$ as a sequence of random variables on $\probspace$ as $u_t:=\lim_{T\to\infty}{\avecol{B_{t,T}}}$. The expectation of $u_t$ with respect to $(S,\Sigma,\P)$ and conditional on the state $x_t$, $\E[\,u_t\,|\,x_t\,]$, exists as the $n_t$ of elements of $u_t$ are each bounded between $0$ and $1$, so we may now define the variable $\phi_t$ mentioned in the statement of the proposition by 
 \begin{align}
\label{eqn-phi-defn}
\phi_t\;:=\; \E[\,u_t\,|\,x_t\,] \,.
\end{align}
To prove the third `core' property of $\phi_t$, we begin with part~\ref{haj-avecol} of Lemma~\ref{lemma:Hajnal} and then the chain property of conditional expectation \citep[][Corollary, page 357]{Scalora/1961}, 
\begin{align*}
\phi_t\;=\; \E[\,u_t\,|\,x_t\,] & \;=\; \E[\, \lim_{T\to\infty}{(\avecol B_{t,T})}\,|\,x_t\,] \\
& \;=\; \E[\, \lim_{T\to\infty}{(\,A_{t+1}\avecol B_{t+1,T})}\,|\,x_t\,] \\
& \;=\; \E\big[\,\E[\, \lim_{T\to\infty}{(\,A_{t+1}\avecol B_{t+1,T})}\,|\,x_t, x_{t+1}\,] \,\big|\,x_t\,\big] \,.
\end{align*}
We continue with interchanges of operators that are permitted because the quantities are all non-negative, and we apply the `stronger Markov property' that conditioning on $x_t$ and $x_{t+1}$ for events occurring at or after period $t+1$ is equivalent to conditioning just on  $x_{t+1}$,
\begin{align*}
\phi_t\ & \;=\; \E\big[\,\E[\, A_{t+1} \lim_{T\to\infty}{\avecol B_{t+1,T}}\,|\,x_t, x_{t+1}\,] \,\big|\,x_t\,\big]\\
& \;=\; \E\big[\, A_{t+1} \,\E[\,\lim_{T\to\infty}{\avecol B_{t+1,T}}\,|\,x_t, x_{t+1}\,] \,\big|\,x_t\,\big]\\
& \;=\; \E\big[\,A_{t+1}\phi_{t+1} \,\big|\,x_t\,\big] \,,
\end{align*}
as required to show the core property (iii) of $\phi_t$. Non-negativity and summing to $1$ are properties preserved from the columns when we defined $\phi_t$ as an expectation over a limit of the average column of a rectangular stochastic matrix. This completes the proof of the existence of $\phi_t$ as claimed in the statement of the proposition.

Turning to uniqueness, suppose there is a sequence of variables $(\psi_t)_{t=1,2,3\dots}$ also satisfying the three conditions in the statement of the proposition. Then
\begin{align}
\label{psi-recursion}
\psi_t & \;=\;\E[\,A_{t+1} \psi_{t+1}\,|\,x_t\,] 
\;=\;\E[\,{A_{t+1}}A_{t+2}\dots A_T) \psi_{T}\,\big|\,x_t] 
 \;=\;\E[\,B_{t,T} \psi_{T}\,|\,x_t\,].
\end{align}
We can write $B_{t,T}$ as the outer product of the average of the columns of $B_{t,T}$ and a row vector of dimension $n_T$ each of whose elements equals $1$,  plus a bounded residual term $D_{t,T}$, specifically,
\begin{align*}
B_{t,T}\;=\; \avecol(B_{t,T}) \bone^T + D_{t,T} \,.
\end{align*}
This equality defines $D_{t,T}$, and we know that the maximum absolute value of the elements of $D_{t,T}$ is less than $\rho(B_{t,T})$, as that is the maximum range from lowest to highest in any row of $B_{t,T}$. Substituting for $B_{t,T}$ in equation~(\ref{psi-recursion}),
\begin{align*}
\psi_t\;=\; \E[\,(\avecol(B_{t,T}) \bone^T + D_{t,T}) \psi_t\,|\,x_t\,] \;=\;  \E[\,\avecol(B_{t,T})\,|\,x_t\,] +  \E[\, D_{t,T} \psi_t\,|\,x_t\,] \,
\end{align*}
and, subtracting $\phi_t$, we have
\begin{align}
\label{eqn:psi-phi}
\psi_t-\phi_t\;=\; \E[\,\avecol(B_{t,T})\,|\,x_t\,] -\phi_t+  \E[\, D_{t,T} \psi_t\,|\,x_t\,] \,
\end{align}
Note that by construction of $\phi_t$ and $u_t$ earlier in the proof, and by an interchange of operators permitted because all the variables are non-negative,
\begin{align*}
\phi_t\;=\;\E[\,u_t\,|\,x_t\,]\;=\;\E[\,\lim_{T\to\infty}{\avecol(B_{t,T})}\,|\,x_t\,]\;=\;\lim_{T\to\infty}{\E[\,\avecol(B_{t,T})\,|\,x_t\,]} \,.
\end{align*}
Now, letting $T\to\infty$ in equation~(\ref{eqn:psi-phi}), the difference expressed in the first and second terms on the right hand side approaches zero.   The third term tends to zero, as the maximum absolute value of an element of $D_{t,T}$ is tending to zero and post-multiplication by $\psi_t$ places a convex combination of elements of $D_{t,T}$ into each element of the product vector. It follows that  $\psi_t\,=\,\phi_t$, proving the uniqueness of $(\phi_t)_{t=1,2,3\dots}$ as required.
\end{proof}

The following proposition is similar to the previous proposition, but it assumes homogeneity of the Markov process and time-invariance of the measure. This allows a weakening of the scrambling condition required, and also allows a further claim.

\begin{proposition}
\label{proposition:defining-fitness-strong-ergodicity}
In the homogeneous version of the abstract finite population model with Markov processes $(x_t)_{t=1,2,3\dots}$ and $(x_t,A_t)_{t=1,2,3\dots}$ on a probability space $(S,\Sigma,\P)$, assume time-invariance with period $k\ge 1$, and that the random products $B_{t,T}$ satisfy the weak scrambling condition,
\begin{align*}
\lim_{T\to\infty}{\P^{t,x}\{\, \lambda(B_{t,T})\;>\; 0 \,\} }\;=\;1\qquad x\in X,\; t=1,2,3\dots \,.
\end{align*}
Then there exists a unique sequence of random variables $(\phi_t)_{t= 1,2,3\dots}$ on $(S,\Sigma,\P)$ satisfying (i) $\phi_t$ is a non-negative vector of dimension $n_t$, (ii) the sum of the elements of $\phi_t$ equals $1$, and (iii) $\phi_t\;=\;\E[\,A_{t+1} \phi_{t+1}\,|\,x_t\,]$. Further there exists a measurable function $h\colon X\to \bigcup_{i=1}^{n_{\max}}{\mathbb{R}^i}$ such that $\phi_t\,=\,h\circ x_t$.
\end{proposition}

\begin{proof} 
The argument for the most part parallels the proof of Proposition~\ref{proposition:defining-fitness-weak-ergodicity}. The existence argument begins by noting that for the same reasons as given in the proof of Proposition~\ref{proposition:defining-fitness-weak-ergodicity}, the columns of $B_{t,T}$ have lower and upper bounds that contain the bounds for $B_{t,T+1}$, that is, the `nested bounds property' holds. Again, by showing that the distance between the bounds tends to zero, we can show that the columns of $B_{t,T}$ tend to a common limit as $T\to\infty$. The route here is different, but once the $P^{t,x}$-almost sure existence of the limit is established, the proof of existence in Proposition~\ref{proposition:defining-fitness-weak-ergodicity} completes the argument. Uniqueness follows in just the same way as in the earlier proposition. The final claim about the dependence of $\phi_t$ on $x_t$ is new here and the argument will be given in full.

We first sketch the rest of the proof of existence. The route to showing that the bounds for the columns of $B_{t,T}$ approach each other will use the measure $\P^{t,x}$ and expectation $\E^{t,x}$ over $(S,\Sigma)$. We begin by showing that, for each $t$ and $x$, $(\E^{t,x}[\,\rho(B_{t,T})\,])_{T= t+1,t+2,t+3\dots}$ tends to zero as $T\to\infty$, implying that $\lim_{T\to\infty}\rho(B_{t,T})\,=\,0$ with $\P^{t,x}$-probability $1$, which in turn implies that the distance between the upper and lower bounds of the columns in $B_{t,T}$ tend to zero $\P^{t,x}$-almost surely. In such a case, the limit $u_t\,:=\,\lim_{T\to\infty} \avecol B_{t,T}$ will be shown to exist as a random variable on $\probspace$, and we will then refer to the proof of Proposition~\ref{proposition:defining-fitness-weak-ergodicity}.

\sloppy We fix $t$ and $x$, and focus on the infinite subsequence
$(\E^{t,x}[\,\rho(B_{t,t+M k})\,])_{M=1,2,3\dots}$ of $(\E^{t,x}[\,\rho(B_{t,T})\,])_{T= t+1,t+2,t+3\dots}$.
By part~\ref{haj-part-scramble} of Lemma~\ref{lemma:Hajnal}, $\rho(B_{t,T})$ is non-increasing in $T$, and the same therefore holds true for the expectations.   It follows that the non-negative subsequence  $(\E^{t,x}[\,\rho(B_{t,t+M k})\,])_{M=1,2,3\dots}$ also converges to a lower limit  $R\ge0$.   To show that $R=0$, we will assume that $R>0$ and obtain a contradiction. 

We begin by choosing $N$ and then $M$.   The weak scrambling condition and time-invariance of period $k\ge1$  allows us to choose $N$ such that
\begin{align*}
\P^{t,x}\{\,\lambda(B_{t+M k,t+(M+N) k})\,>\,0 \,\} & \;>\;1 - R/2,  \qquad M=1,2,3,\dots .
\end{align*}
We also consider $g\colon[0,1]\to [0,1]$ defined by
\begin{align*}
g(\gamma)\;:=\;\P^{t,x}\{\,\lambda(B_{t+M k,t+(M+N) k})\,>\,\gamma \,\}  \,.
\end{align*}
Then $g$ is a decreasing right-continuous function, which is independent of $M$ by time periodicity, and we have seen that $g(0)>1-R/2$. It follows there exists a $\gamma>0$ such that $g(\gamma) > 1 - R/2$.  We now define $\Lambda_M\in \Sigma$ by
\begin{align*}
\Lambda_M\;:=\;\{\,s\in S\,|\,x_t=x, \,\lambda(B_{t+M k,t+(M+N) k})\,>\,\gamma \,\} .
\end{align*}
The set $\Lambda_M$ may depend on $M$, but the following values for $\kappa$ and $R'$ are independent of $M$, by time-invariance with period $k$:
$$
\kappa := g(\gamma), \qquad R' = \gamma(R-(1-\kappa)).
$$
Note that $\kappa \in (1-R/2,1]$ and $R'>0$.   We may take $M$ sufficiently large to provide that 
\begin{align}
\label{eqn:M-bound}
 \E^{t,x}[\,\rho(B_{t,t+M k})\,] - R \;\le\; \frac{R'}{2}\,.
\end{align}
These values of $M$, $N$, $\Lambda_M$ and $\gamma$ will be required to prove the contradiction.

The next step towards a contradiction is to invoke part~\ref{haj-part-range} of Lemma~\ref{lemma:Hajnal} to obtain that 
$$
\E^{t,x}[\,\rho(B_{t,t+(M+N) k})\,]\le\,\E^{t,x}\big[\,\big(1-\lambda(B_{t+M k,t+(M+N)k})\big) \rho(B_{t,t+M k})\,\big].
$$
This shows that the reduction from $\E^{t,x}[\,\rho(B_{t,t+M k})\,]$ to $\E^{t,x}[\,\rho(B_{t,t+(M+N) k})\,]$ has a lower bound,
\begin{align*}
\E^{t,x}[\,\rho(B_{t,t+M k})\,] - \E^{t,x}[\,\rho(B_{t,t+(M+N) k})\,] & \;\ge\;\E^{t,x}[\,\rho(B_{t,t+M k})\,]\,-\,\E^{t,x}[\,(1-\lambda(B_{t+M k,t+(M+N) k})) \rho(B_{t,t+M k})\,] \\
& \;=\;  \E^{t,x}[\,\lambda(B_{t+M k,t+(M+N) k}) \rho(B_{t,t+M k})\,] \,.
\end{align*}
We will now find a succession of further lower bounds. First, decompose the expectation into two parts, on $\Lambda_M$ and its complement $\Lambda_M^c$ in $S$, showing that
\begin{align*}
 & \E^{t,x}[\,\lambda(B_{t+M k,t+(M+N) k}) \rho(B_{t,t+M k})\,] \\
 & \quad \;=\;  \kappa \E^{t,x}[\, \lambda(B_{t+M k,t+(M+N) k}) \rho(B_{t,t+M k})\,|\,\Lambda_M\,] + (1-\kappa)\E^{t,x}[\, \lambda(B_{t+M k,t+(M+N) k}) \rho(B_{t,t+M k})\,|\,\Lambda_M^c\,] \,,
\end{align*}
where all terms are non-negative so that $\kappa\E^{t,x}[\, \lambda(B_{t+M k,t+(M+N) k}) \rho(B_{t,t+M k})\,|\,\Lambda_M\,]$ is also a lower bound. Then, by the definition of $\gamma$ and $\Lambda_M$, $\gamma\le \lambda(B_{t+M k,t+(M+N) k})$ over $\Lambda_M$, allowing a further lower bound of $\gamma \kappa\E^{t,x}[\,\rho(B_{t,t+M k})\,|\,\Lambda_M\,]$. A further decomposition into $\Lambda_M$ and $\Lambda_M^c$ shows that
\begin{align*}
\E^{t,x}[\, \rho(B_{t,t+M k})\,] & \;=\; \kappa\E^{t,x}[\, \rho(B_{t,t+M k})\,|\,\Lambda_M\,] + (1-\kappa)\E^{t,x}[\, \rho(B_{t,t+M k})\,|\,\Lambda_M^c\,] .
\end{align*}
Then it follows that
\begin{align*}
R & \;\le\; \kappa\E^{t,x}[\, \rho(B_{t,t+M k})\,|\,\Lambda_M\,] + (1-\kappa), \\
R -  (1-\kappa) & \;\le\; \kappa\E^{t,x}[\, \rho(B_{t,t+M k})\,|\,\Lambda_M\,] \,,
\end{align*}
and so our final bound for the reduction is 
\begin{align}
\label{eqn:reduction-bound}
\E^{t,x}[\,\rho(B_{t,t+M k})\,] - \E^{t,x}[\,\rho(B_{t,t+(M+N) k})\,] \;\ge\; \gamma (R - (1 - \kappa)) = R'\,.
\end{align}
Subtracting equation~(\ref{eqn:reduction-bound}) from equation~(\ref{eqn:M-bound}) now yields
\begin{align*}
\E^{t,x}[\,\rho(B_{t,t+(M+N) k})\,]- R \;\le\; - \frac{R'}{2} \,.
\end{align*}
This is a contradiction, as $\E^{t,x}[\,\rho(B_{t,t+(M+N) k})\,]$ is a member of the monotone decreasing sequence  $(\E^{t,x}[\,\rho(B_{t,t+M k})\,])_{M=1,2,3\dots}$ with limit $R$, and the right hand side is negative.   The consequence is that the assumption that $R>0$ is false, and then it follows that $R=0$. As noted earlier, $R$ must also be the limit for $(\E^{t,x}[\,\rho(B_{t,T})\,])_{T= t+1,t+2,t+3\dots}$.

The vanishing of $R$ in the context of the nested bounds property mentioned at the beginning of the proof establishes that with $\P^{t,x}$-probability $1$, each column of $B_{t,T}$ converges to the same value, which by homogeneity of the process and the strong Markov property depends on $x$ but not on $t$. Thus we may define (using the superscript `dir' for `direct' as we will obtain similar functions later by other means), a function $h^\text{dir}\colon X\to \bigcup_{i=1}^{n_{\max}}{\mathbb{R}^i}$ as follows:
\begin{align*}
h^\text{dir}(x)\;:=\; \E^{t,x}[\,\lim_{T\to\infty}{\avecol(B_{t,T})}\,] \,,
\end{align*}
We will use $h^\text{dir}$ later in the proof, and will return to its measurability.

The convergence of the limit with $\P^{t,x}$-probability 1 shows that the limit also converges with $\P$-probability $1$, as the integral of the constant function $1$ with a probability measure itself equals $1$. We note that $B_{t,T}$ and therefore $\avecol{B_{t,T}}$ are $\P$-measurable functions, and recall that the pointwise limit of measurable functions is itself measurable. Thus, we may define $(u_t)_{t=1,2,3,\dots}$ as a sequence of random variables on $\probspace$ as $u_t:=\lim_{T\to\infty}{\avecol{B_{t,T}}}$. The statement of existence of $(\phi_t)_t$ claimed in the proposition now follows from the arguments in the proof of Proposition~\ref{proposition:defining-fitness-weak-ergodicity} following its own definition of $u_t$, and we recall  definition (\ref{eqn-phi-defn}) as $\phi_t\;:=\;\E[\,u_t\,|\,x_t\,]$.

The proof of uniqueness of $(\phi_t)_{t= 1,2,3\dots}$ also proceeds as in Proposition~\ref{proposition:defining-fitness-weak-ergodicity}.

Before the next step, it is necessary to establish the measurability of $h^\text{dir}$ on $(X,\Xi)$. We temporarily suppose the initial condition of the population process is given by $\P_{x_1}\,=\,\mu$ for some arbitrary measure $\mu$ on $(X,\Xi)$, and note because $h^\text{dir}$ is defined for all $x$ that
\begin{align*}
h^\text{dir}(x)\;=\; \E^{t,x}[\,\lim_{T\to\infty}{\avecol(B_{t,T})}\,] \;=\;\E[\,\lim_{T\to\infty}{\avecol(B_{t,T})}\,|\,x_t\,](x)\quad\text{with $\mu$-probability $1$} \,,
\end{align*}
from which we conclude that $h^\text{dir}$ is measurable on $(X,\Xi)$ apart from a set of $\mu$-measure zero. As $\mu$ is arbitrary, this shows $h^\text{dir}$ is measurable on $(X,\Xi)$.

To prove the final claim we begin by showing that $\phi_t$ can be written as a measurable function of $x_t$. To apply  a lemma of \citet{Kallenberg/2002}, begin by defining the set $U^+\,:=\, \bigcup_{i=1}^{n_{\max}}{\mathbb{R}^i_{\ge 0}}$, and note that $\phi_t\in U^+$ by statements already proved in the proposition. The space $U^+$ can be given a metric that is Euclidean for vectors with the same dimension, and otherwise the shorter vector is first extended to the same dimension with elements equal to $-1$. $U^+$ is not simply connected with this metric, but is Polish and Borel in the sense of \citet{Kallenberg/2002}. Lemma 1.13 of \citet{Kallenberg/2002} now establishes, in our context and notation, that given the measurable functions  $\phi_t$ and $x_t$ from the space $S$ into measurable spaces $U^+$ equipped with its Borel measure and $(X,\Xi)$, respectively,  $\phi_t$ is $x_t$-measurable iff there exists some measurable mapping $h_t\colon X\to U^+$ with $\phi_t\;=\;h_t\circ x_t$. But $\phi_t$ is defined in equation~(\ref{eqn-phi-defn}) as a conditional expectation on $x_t$ and so is $x_t$-measurable: thus the functions $h_t$ exist. 

A subtlety of these functions $h_t$ must be explored in relation to the time-invariance of $\P$ with periodicity $k\ge 1$. We write $t=M k+N$ for integers $M\ge 0$, $1\le N\le k$. The subtlety is that the measure over $X$ by which $h_t=h_{Mk+N}$ is measurable is $\P_{x_N}$,  namely the measure of the population state over $X$ in phase $N$ of the cycle. The functions $h_t$ also cycle, with $h_t=h_{Mk+N}=h_N$. Expanding the property $h_N(x)=\phi_t(x)$ by substituting for $\phi_t$ and then for $u_t$, we compare the direct and indirect $h$-functions,
\begin{align*}
h^\text{dir}(x)\, & =\,\E^{t,x}[\,\lim_{T\to\infty}{\avecol{B_{t,T}}}\,] \\
h_N(x)  & = \E[\, \lim_{T\to\infty}{\avecol{B_{t,T}}}\,|\,x_N\,](x) \quad\text{$\P_{x_N}$-a.e., $N=1,2,3\dots$} \,.
\end{align*}
Because $h^\text{dir}$ is defined for all $x$ and not just almost all, we conclude that
\begin{align}
\label{eqn:hequality}
h^\text{dir}(x)\, & =\,\ h_N(x) \quad\text{$\P_{x_N}$-a.e., $N=1,2,3\dots$} \,,
\end{align}
which means, to express it informally, that where a state occurs in more than one of the population phases, it has the same fitness vector in the different phases. Thus we have 
\begin{align*}
\phi_t\,=\;h_t\circ x_t \;=\;h^\text{dir}\circ x_t\quad\text{for all $t$,} 
\end{align*}
and so the choice of $h=h^\text{dir}$ fulfils the final claim of the proposition.  \end{proof} 

The assumptions of the propositions differ --- as discussed less technically in Section~\ref{sec-limits} below. Proposition~\ref{proposition:defining-fitness-weak-ergodicity} does not assume that the stochastic process is homogeneous, which means that the transition kernel from the state at period $t$ to the measure over possible states at period $t+1$ may differ for different $t$. This permits secular change in parameters such as environmental variables, but the proposition then requires the strong scrambling condition. Proposition~\ref{proposition:defining-fitness-strong-ergodicity}  makes some stronger assumptions, namely homogeneity of the Markov process and (possibly periodic) time-invariance of the measure over population states, but it has to satisfy only the weak scrambling condition to ensure the existence of fitness. The difference in scrambling conditions is that the weak form would permit the fraction of shared ancestry to diminish as time goes on, which could imply a separation into less-and-less interbreeding sub-populations that leaves a population that is not fully mixed even in the limit. With the assumptions of homogeneity and time-invariance, however little mixing there is, it will continue at the same level for ever: the weak form therefore suffices. The second proposition, through the same assumptions, establishes that the fitness vector is a function of the population state in a way that is indepenent of time.

There are assumptions about a Markov process, for example involving continuity of the transition kernel and compactness of the state space, that can guarantee the existence of a time-invariant measure \citep[see e.g.][Section 19.2]{Aliprantis/Border/2006}. Here we simply assume that we are dealing with such a measure. If the process has more than one time-invariant measure then any one can be chosen here, and the fitnesses will depend on that choice. In many biological applications, mutation will prevent any locking in of the genotypes, and there will be a time-invariant measure that is unique up to phase shifts in the possibly periodic equilibrium.

The very technical distinctions between the assumptions of the two propositions affect the mathematics used to prove the existence of fitness. Note that although fitness can be \emph{defined} without assuming that the Markov system is homogeneous and the measure is time-invariant, some of the things one might want to \emph{do} with fitness may require one or both of these assumptions anyway.

\section{Interpreting the result in biological terms}
\label{sec-bio-interp}

This section begins with a verbal version of the statements of the two rather similar propositions of Section~\ref{sec-model}, then looks first at biological interpretations of the ancestry matrix and its products, two key ingredients of the argument that calculate shares of ancestry, a central idea in biological intuitions about fitness. Then it considers the information that can be contained in the `population state', and the main points will be that a very broad range of information can be contained in it, and that the existence of fitness is guaranteed in just the same way whatever information that is: we need not spell out the nature of the information to prove the existence of fitness.

The assumptions are only that we have a finite population in discrete time that may vary in size, allowing overlapping generations, that the ancestry of each new offspring can be portioned out among the members of the population in the previous period, and the Markov assumption that we can represent the state of the population in such a way that the distribution of future states is determined by the current state. The ancestry of a surviving individual is assigned entirely to itself in the preceding period.  In broad terms, then, we interpret the propositions as saying that, given the population is not subdivided into separate subpopulations, an assumption we will return to in more detail, we can define a unique quantity for each individual in each period that satisfies the following properties:
\begin{enumerate}
\item the quantity is non-negative,
\item in each period, the sum over the population equals $1$,
\item an individual's value in period $t$ is equal to the expectation of the sum of the values in period $t+1$ of
\begin{enumerate} 
\item its surviving self (this contribution equals zero if the individual dies before the next period), and
\item its share of each new offspring's fitness in the next period, where the share is the fraction of that offspring's ancestry provided by the individual,
\end{enumerate}
\item in a time-invariant process, which is `stochastically constant' but allows environmental, genetic and other variation within a Markov framework, the quantity depends only on the current state of the population and not (otherwise) on time.
\end{enumerate}
These are the properties one might wish to be possessed by \emph{fitness}, and indeed we will use this term for the quantity. A rescaled version is `unit-scale fitness', which equals fitness times the current population size. The population mean of `proportional fitness' is equal to one divided by the population size, while the population mean of unit-scale fitness always equals one. This section goes on to give more detail on how the mathematical result is linked to these properties.

First, the meaning of the elements of the ancestry matrix $A_t$, and of consecutive matrix products $B_{t,T}$, is considered, and then the derivation of fitness is set out. The term `ancestry' is used to describe the quantifiable assignment of the \emph{expected} contributions of past individuals at a given earlier period to a given individual, where the expectation is based on the pedigree. It is not the same as tracking the actual fraction of genetic material, because that would be altered by drift and natural selection. It is unlikely but in principle possible that you have inherited no nuclear genes from your maternal grandfather, simply by the chances of segregation of genes at gametogenesis; for an ancestor 20 generations ago, the chances are much higher.

The stochastic process in the proposition has two components in each period, the population state $x_t$ (consisting of at least the population size $n_t$), and an associated matrix $A_t$. The columns of $A_t$ and the rows of $A_{t+1}$ both represent the individuals present in the population in period $t$, and the columns of $A_{t+1}$ represent the individuals present in period $t+1$. Each individual at $t+1$ is assumed to have its ancestry divided among the individuals in period $t$, and those proportions, summing to one, are the corresponding entries in the matrix. The $i,j$ element of $A_{t+1}$ is therefore the expected fraction of $j$'s ancestry to derive from individual $i$. Matrix multiplication implies that the $i,j$ element of $A_{t+1}  A_{t+2}$ is the expected fraction of the ancestry of an individual $j$ from period $t+2$ to derive from individual $i$ in period $t$. This multiplication can be continued, and the elements of the product from $t+1$ to $T$, denoted $B_{t,T}$ in the mathematics, tell us what fraction of the ancestry of individual $j$ in period $T$ derives from individual $i$ in period $t$.

\begin{figure}
\includegraphics[scale=0.2]{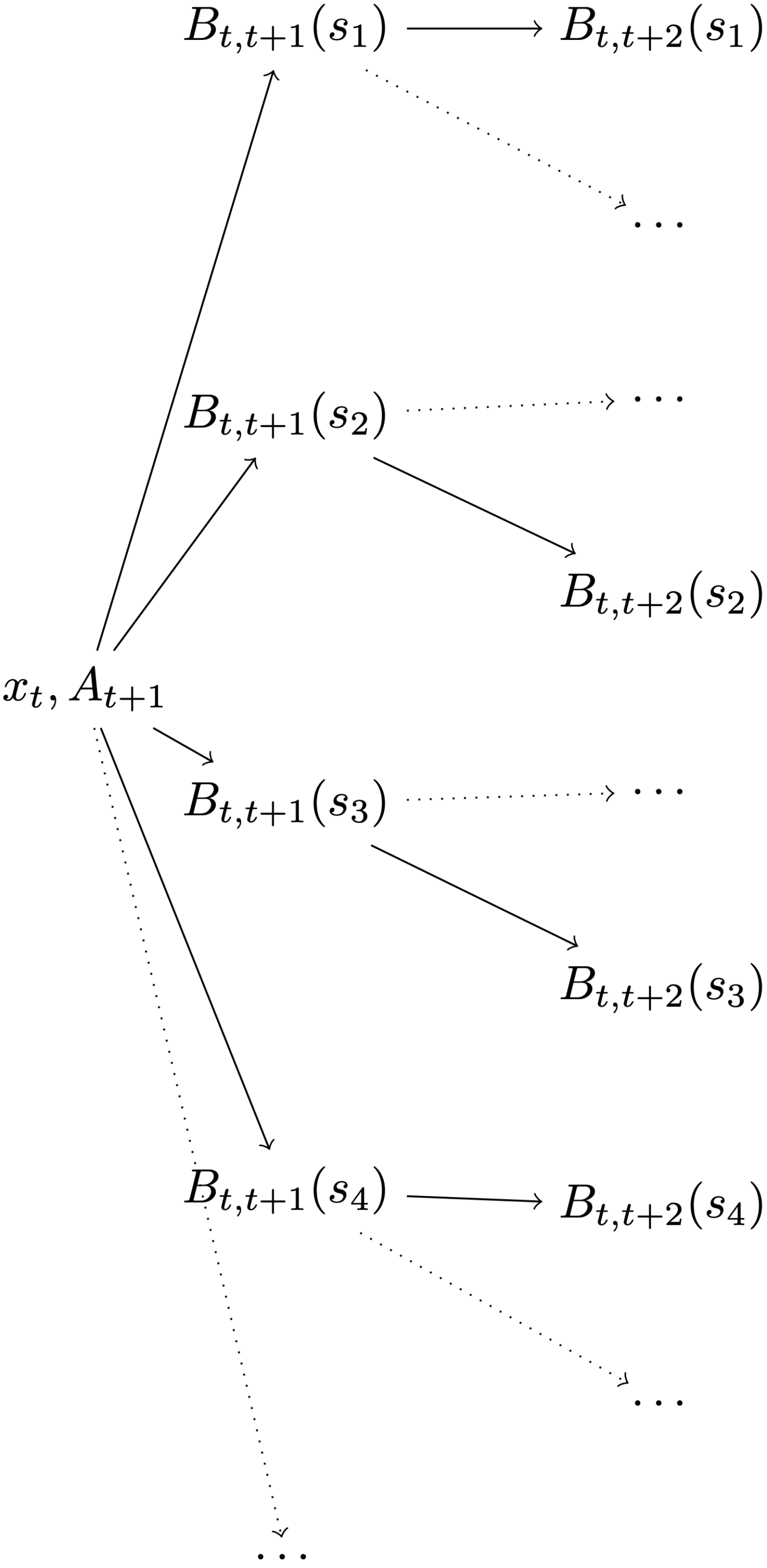}
\caption{An illustration of a small number of `branches of uncertainty'. Each element of $S$ specifies a simultaneous realisation of all the random variables, and all four branches shown share the same initial realisation of $(x_t,A_{t+1})$ and thus share the same population size in period $t$. The four branches $s_1$ to $s_4$ are shown with the solid arrows, and the dotted arrows represent a (possibly very large) number of unillustrated branches. Thus, the $B_{t,T}$ all share that same number of rows, as the rows represent the population in period $t$. One main point in the proofs is to show that the limit of the $B_{t,T}(s)$, $T\to\infty$, has equal columns for almost all $s$, and the scrambling conditions ensure this. The values in the limiting column represent the contribution to the limiting gene pool of the individuals in the population in period $t$ \emph{on that particular branch of uncertainty} but will in general be different between branches. Fitness is calculated by taking the expectation, over all of the branches, of that limiting column.}
\label{fig-branches}
\end{figure}

For a fixed starting point $t$, as the end point $T$ increases, the matrix will always have the same number of rows, but the number of columns will vary according to the population size in period $T$. The argument of the propositions is that on almost all branches into the uncertain future (see Figure~\ref{fig-branches}), the columns of the matrix become more and more equal and in the limit become equal, approaching some column as a limiting value (but that limiting column need not be the same along the different branches of uncertainty). This means that far enough into the future, an individual now makes the same proportional contribution to each of the members of that distant population. This makes sense as there is a `scrambling condition' that prevents division into non-interbreeding subpopulations, which will be discussed later. However, although that fraction will be the same for each progenitor on one branch of the tree, we have already noted that those fractions will not be same across the different branches of uncertainty. In some branches, one current individual has been very successful and had many offspring that in turn had many offspring, while in other branches of uncertainty the same individual died before reproducing. Although the fractions will be different over the different branches, we can take the average value for an individual of their eventual contribution, and this average is the \emph{expected} fraction of the eventual ancestry of that individual. This we interpret as fitness. Because the matrix entries are all proportions, if we work out this fitness for all individuals in a given population, their fitnesses sum to $1$. The `unit-scale fitnesses' defined above \emph{average} to $1$.

It is clear that fitness in this sense satisfies the intuitive condition about the fitness of one individual being derived from the fitnesses of its surviving self and of its offspring. Let us now look at various ways in which this result about the existence of fitness is very general. We begin by looking just at the matrix $A_t$, then consider information contained in $x_t$ beyond the population size $n_t$.

First, we allow overlapping generations by simply supposing that if individual $i$ survives, then there is an individual in the next period all of whose ancestry derives from $i$, and clearly this can go on for a number of periods. It may even be that there is no reproduction between $t$ and $t+1$, and all that happens is that some or all individuals survive. Asexual reproduction can be represented in the same way, so that more than one individual in the next period may have all its ancestry deriving from $i$, namely itself if it survives and all its asexual (apomictic and/or automictic) offspring.

The variable $x_t$ appears to be simply formally present in the propositions above, but it is of great importance, and can carry many different kinds of information. One significance is that fitness is defined without even having to know what that other information is, and another is that an individual's fitness will in general depend on whatever information is contained in the $x_t$. Consider population structure and mating system as one kind of information. If we have a population in a \citet{Wright/1969}'s island model, $x_t$ needs to contain the information about which individual is in which island. With \citet{Wright/1969}'s isolation-by-distance, $x_t$ needs to include which individual is at which node in the network, as well as the overall shape of the network. But $x_t$ might put different numbers of individuals in each island, and the network may not be regular, and may itself evolve over time; in general, the population structures embraced by the model are not limited except by the scrambling condition. In particular, and in contradistinction to the usual models that impose symmetry \citep[e.g. the classic works of][and the literatures they have inspired]{Taylor/Frank/1996, Rousset/2004}, the present approach allows each individual to be in a different situation and have a different fitness. There is no assumption of independence or exchangeability of individuals in the model. Of course, simply defining fitness is not the only purpose of a model and it remains merely an ambition, for example, to match the significant results of \citet{Lehmann/Rousset/2020} on inclusive fitness within the current framework.

A second kind of information that $x_t$ may include is the kind that is often incorporated in conventional class-structured models. Sex and age for each individual, for example, would be included in $x_t$. Size or resource-endowment could also be included, and this permits some sophistication. The size of an offspring will often reflect parental investment, and affect survival chances. The model allows $x_t$ to include information about the investments likely to be made by the two parents $i$ and $j$, and to pass on to $x_{t+1}$ the information about how large that offspring is. Thus, an individual that makes more parental investment that translates into better survival and reproduction over the offspring's lifetime would benefit correspondingly more from that offspring in terms of ancestry, and so would increase one of the contributions to its fitness.

A third kind of information that $x_t$ may include is about `what individuals know'. For example, if individuals remember their nestmates as individuals for their whole lifetime, then $x_t$ may record that individual $i$ `knows' that $j$ was its nestmate. The significance, when we cash out our metaphor, is that a strategy such as `help a known nestmate but not anyone else' may exist, and in this case $i$ would help $j$. $x_t$ can keep this information of `what is known and by whom' and so the model applies to models of social behaviour in which individuals can pick out known/presumed relatives, which is an empirically important property not possessed by any current mathematical model of social behaviour we are aware of.

Fourth, $x_t$ may also include environmental information such as temperature and rainfall, and this could be derived from external information in the heterogeneous case of Proposition~\ref{proposition:defining-fitness-weak-ergodicity}, or by incorporating a Markov process of the weather into the overall Markov processes in the homogeneous case of Proposition~\ref{proposition:defining-fitness-strong-ergodicity}.

Fifth and finally for this section, note that fitness is defined here without any regard to whether there is genetic variation or not, thus it could define a purely ecological fitness. In broad terms, this independence of genetics makes sense of biological discussions of fitness in situations in which the genetics is unknown or simply unemphasised, including much life-history theory. But $x_t$ can contain information on the genotypes of individuals, and for natural selection to occur in the model those genotypes must affect the ancestry matrix $A_{t+1}$ and/or the information contained (beyond simply the offspring genotypes) in the next period's state $x_{t+1}$. This is noteworthy. Previous attempts to apply ideas of `reproductive value', a concept whose purpose is to pull back from the future information on the limiting share of a gene pool, have generally constructed their future without taking genetic variation into account, beginning with \citet{Fisher/1930ed1} who ignored genotype and based his reproductive values just on age in his fundamental theorem model, and just on sex in his sex ratio model. The inclusion of genotypes means that our model can already incorporate selection of genes, and all the panoply of Mendelian inheritance. If $x_t$ does contain genetics, then mutation is only a detail of the transition kernels and so already incorporated. Note that by our definition an individual's ancestry is evaluated by biological parenthood and is not affected by mutation at one or even many loci.

\citet{Hamilton/1964} began his study of social behaviour by introducing `neighbour-modulated fitness', which was in one sense just the same as Darwinian fitness in that it equalled an individual's number of offspring: the significant formal difference was that previous models had defined fitness in a model that excluded social interactions, whereas neighbour-modulated fitness was defined in a model that allowed social interactions. The remaining difference was that Hamilton introduced his assumption of additivity of fitness interactions by requiring this fitness to be a sum of a contribution from each individual in the population. Fitness as defined in the current paper makes no such assumption of additivity, but is defined in a model that permits social interactions.

Drawing this section to a close, we note technical consequences of all these possibilities for $x_t$. The fitnesses defined by the propositions will depend on $x_t$. Thus, if we allow all of the kinds of information to be included, an individual's fitness will depend on its sex and age, on its kin-network, on its geographical position, on its resource endowment, and on the information it possesses (to translate: on the information on which it can condition its decisions). This is no surprise as a biological statement: but our model recognises these factors, and tells us how (admittedly only in high principle) to calculate fitness with these very realistic complications. This is an important reconciliation between biological commonsense and mathematical biology.

\section{Sexual reproduction is special}
\label{sec-sex}

Many studies of natural selection use asexual models, as for many purposes the difference between sexual and asexual reproduction may seem incidental. With the present approach, however, the difference is marked. The mathematical result depends on genomes becoming more uniform in their ancestry over time, following \citet{Hajnal/1958}'s idea of scrambling. Specifically, we assume that after some number of periods, we can take any two members of the later population, and they will share at least some ancestry in the earlier period. They must have at least one ancestor in common at that earlier period. With sexual reproduction there are many ways this can happen, and different pairs of individuals can share different ancestors, but with purely asexual reproduction the scrambling condition of the propositions can be met only when the entire later population descends from just one earlier individual.

To be sure, this way of meeting the assumption for an asexual population will ensure the conclusion, and it need not be the same earlier individual in every branch of uncertainty. Thus, the fitnesses in the earlier period will reflect the chance that each individual becomes the unique ancestor. However, some kinds of selection will not very happily coexist with this assumption. For example, negative frequency dependence that tended to maintain an intermediate allele frequency could delay the time at which there was a unique ancestor, though in a finite population such a time would be eventually inevitable on any reasonable model.

One way to understand the process of the approach to full mixing is to follow dynamic programming, and envisage some set of `final payoffs' in some remote period $t_{\operatorname{distant}}$. These would be a complete set, with a value chosen for each individual in each possible state of the process. The process of mixing of ancestry reduces the strength of dependence of current fitness on the choice of those final payoffs, as each current individual has a distribution of ancestry over the population at $t_{\operatorname{distant}}$, and that distribution becomes more and more similar to that of the other current individuals as we take into account the events that unfold over time from now until $t_{\operatorname{distant}}$. Note that the approach to equality arises for one particular path into the future, though for \emph{each} particular path (technically, for \emph{almost all} such paths); but  averaging over the uncertainty involves averaging over the outcomes of those paths, and the approach to equality of the columns in each path implies approach to equality of the columns in the average. If the columns of the matrix $B_{t,T}$ actually become equal for some $T<t_{\operatorname{distant}}$ along a path, the final payoffs at $t_{\operatorname{distant}}$ become completely irrelevant, as the fitnesses equal the values in the columns of the matrix, whatever the final payoffs may be. In an asexual population, until the moment of a unique ancestor, it is possible for selection to change direction, and for a thitherto disfavoured allele to become strongly favoured because of some environmental change, and to wipe the effects of all earlier periods. In a model with at least some sexual reproduction, each sexual offspring of distinct parents tends to pull the columns towards equality, and the cumulative effect is formalised by Hajnal's scrambling property. In the asexual case, there is no slow movement towards complete scrambling in any one branch of uncertainty although, of course, there is some gradation in the whole ensemble, as the probability of a unique ancestor by period $T$ is likely to rise slowly as $T$ increases.

\citet{Livnat/Papadimitriou/Pippenger/Feldman/2010} and \citet{Vasylenko/Feldman/Papadimitriou/Livnat/2019} link the effect of sex to mathematical ideas of mixing, but their models do not track individuals and the mixing is of genotypes rather than ancestry, so the approach is not the same. However, they do emphasise that sex and asex are markedly different.

\section{Shortening the time steps}
\label{sec-shortening}

The next step towards understanding the result is significant enough to deserve a section of its own. As life is more easily thought of as happening in continuous time rather than in discrete time, and as our model allows individuals to survive from one period to the next, we can reinterpret the system. One natural interpretation is that one time step occurs each breeding season. But nothing stops us interpreting the time step as one day, which for large organisms will be a small interval compared to the interval between breeding seasons -- of course, not all species even have breeding seasons, and our model is all the better for its ecumenism in this respect.

This one day interval would define a fitness for each individual on each day. Why would it change from one day to the next? The individual might reproduce, and some of its fitness on Monday would then derive from its new offspring on Tuesday, as well as from its own surviving self on Tuesday. But for individuals that don't reproduce that very day, many factors will alter the fitness. Chance events, such as finding food, or being injured, will increase or decrease the expected eventual fraction of the population's gene pool. The key to `expected' is, in the model, what information is held in $x_t$, and in practice what information we have at the time. And an individual about to starve to death who happens across food and water will experience an event that greatly changes its expected contribution.

Key to this refinement of the time-scale is that $x_t$ is capable of expansion, from its already generous ambit described in the previous section, to incorporate many more details of an individual that might give rise to day-to-day changes in its expected limiting contribution to the gene pool. During a series of periods in which an individual does not reproduce, it may acquire more resources that would increase their chance of survival, or increase their reproduction conditional on survival, or both or, it may acquire information that improves subsequent decision-making: the core property shows that their fitness this period would naturally be affected by the expectation of the future effects on survival and reproduction. We are quickly running into commonsense everyday biological discussion of life-history tradeoffs, and so must hold ourselves back from repeating the literature: the point is, that the propositions guarantee a fitness exists in such a model, and we can see how biological commonsense links directly to fitness as formally defined by the propositions.

A very positive side of shortening the time steps is that it helps to align the current framework with the important body of work of McNamara, Houston and colleagues \citep[][]{Houston/McNamara/1999, McNamara/Houston/Collins/2001} that shows how fitness maximisation methods can be used to illuminate behaviour in a wide range of models. They used proxies for fitness: for example, in their `small bird in winter' framework they used simple survival to the next breeding season as a proxy. One way to view the current model is that in widening the scope of one side of the McNamara-Houston model to encompass reproduction and the whole future of the population, it follows the spirit of dynamic programming and allows fitness to be precisely identified, doing away with the need for proxies. Of course, that is only in high principle: in any example, and lacking knowledge about the whole system, it would be necessary to use a proxy in practice. Nevertheless, it is satisfying to make a theoretical connection with such generality. The capacious information potentially carried by $x_t$ can handle many `state variables' for each individual in the McNamara-Houston models.

At a level finer than a day, we could even imagine tracking second by second, and studying the strategies of fighting, with $x_t$ tracking the physical location and disposition and other aspects of the strategic situation of two or more combatants, their fitnesses altering as the fight proceeds. One limitation of the model would be effectively resolved with these short time-scales. The current state $x_t$ may contain the genotypes of the current population, but not future genotypes. It follows that studying parent-offspring interactions, as long ago noted \citep{Macnair/Parker/1978, Parker/Macnair/1978}, can be technically problematic because genes from both generations affect the interaction. In the second-by-second version, both parent and offspring are `current individuals' for a long sequence of periods, and so it is unproblematic for both genotypes to affect an interaction.

The reader will notice that while McNamara and Houston and colleagues assume fitness maximisation, we have so far said nothing about fitness maximisation here. The remit has been to define fitness, and leave open for further work pursuing the question of its maximisation, and indeed all its properties beyond those expressed in the Propositions of Section~\ref{sec-model}. Progress may well require further assumptions.

One very technical issue needs to be mentioned here. With smaller time steps, it becomes inevitable that there are strong constraints on which states can follow which other states. The day after Monday will be Tuesday. Proposition~\ref{proposition:defining-fitness-weak-ergodicity} allows the Markov process to be heterogeneous and so applies to this case. Proposition~\ref{proposition:defining-fitness-strong-ergodicity} insists there is a time-invariant equilibrium, but it allows for periodic solutions where the distribution of states is not the same in every period, but the same after a given number of periods have elapsed. This allows for shorter time steps in a different way. In both cases, fitness continues to be defined as the time step is shortened.

\section{Limits to the result and technical remarks}
\label{sec-limits}

There are assumptions made in the model, even though they are substantially weaker than those used in most population genetic models. The stochastic system is Markov, so that if there are dependencies through time, they must be carried in the state $x_t$: fortunately, there is no evident restriction there. More fundamentally, the Markov system is defined, so that given any possible state $x_t$, we know the whole probability distribution of the states in the following period. When $x_t$ includes genetic information, this requires the population genetic system to be dynamically sufficient. We cannot expect to make expectations of variables into the future without having a model of the future. It is enough that we assume such a model exists, it is not necessary to know all the details for the consequences to follow.

A further restriction is that to make sense of the concept of `ancestry', it is necessary to choose a coreplicon \citep{Cosmides/Tooby/1981}. In mammals, for example, the main coreplicons are autosomes, $X$-chromosomes, $Y$-chromosomes, and mitochondria. This choice affects the core of the model: how to allocate the ancestry of an offspring to its parents. With simple sexual diploidy, we assign a half to each parent for autosomes. For $X$ chromosomes, all of a male's ancestry derives from its mother, while a daughter's ancestry is divided equally between mother and father. For $Y$-chromosomes, females are not even included in the matrices, and $A_t$ simply records paternity for males. $Y$-chromosomes and mitochondria have asexual reproduction and thus differ from the first two coreplicons. Of course, we could incorporate a matrix for each of the coreplicons, say $(A^{\text{Aut}}_t,A^{\text{X-chr}}_t,A^{\text{Y-chr}}_t,A^{\text{Mit}}_t)$ in just the same way $A_t$ is currently treated, and this would assign at each time step and for each relevant individual a fitness for each of the coreplicons. Finding links to selection might involve all of these, and it is likely there will be conflict between selection according to the different versions of fitness, as \citet{Cosmides/Tooby/1981} emphasised and articulated, following \citet{Hamilton/1967}'s early work on intra-genomic conflict.

One explicit assumption of the propositions is the strong or weak scrambling condition. We assume that whatever state the population reaches in period $t$, there will come at time at which every pair of individuals will share at least some ancestry (weak version) or at least some non-zero minimal level $r$ of ancestry (strong version) when looking back to period $t$. $r$ is some given constant and must apply across the whole system, but can be as low a positive number as we like. If the weak version fails, then the population has subdivided by some particular period, or is in the process of a subdivision that may well not result in full mixing. With separate subpopulations each of which does meet the scrambling condition, the propositions apply to each subpopulation separately. This makes perfect sense, as we didn't have a biological population in the first place. There are more complicated intermediate cases, which could be worth exploring, but in general much biological work can very reasonably assume one or other scrambling condition.

Although $x_t$ looks as though it is merely present through the calculations in the proof of the propositions, the key to how everything works is the inclusion of the background information contained in it. If $x_t$ specifies each individual's age and sex and genotype, then if one individual survives there is an individual in period $t+1$ of the same sex and genotype (supposing we are studying a species in which neither changes in ontogeny) \emph{but} one period older. Thus, in any application, the information in $x_t$ and how it changes from one period to the next would be all-important. The main take-away from the current work is that before exploring those complications, and therefore in a unified way for all possible complications of circumstances, we are already assured that there exists a quantity we may choose to call fitness with its important defining core property.

A further freedom may be noted in Proposition~\ref{proposition:defining-fitness-weak-ergodicity}. There is no assumption of homogeneity, so there can be secular changes to the environment, for example. Admittedly, we do make the almost certainly untrue assumption that life will go on for ever. A general defence for making this untrue assumption is that we are exploring natural selection and evolution, and the model will be adequate when our ideas of current interest do not involve extinction. A particular defence is to repeat a remark of \citet{Barton/Etheridge/2011}, who also employed matrices representing ancestral connections between individuals in their evolutionary model. They note that sexual reproduction leads to relatively rapid convergence of their reproductive value, a concept merged in the current paper with fitness itself. The half-and-half mixing in meiosis and gametic fusion of sexual reproduction will often lead to the columns of the matrix product becoming quite similar quite quickly. In finite asexual populations, there is a tendency caused by drift that usually results in one current individual becoming the unique ancestor of the population at some future point, a process slower than sexual mixing. But in both cases, though more so for sex, the timescale for convergence of the matrix products that defines fitness may well not rely on the whole Markov system tracing out a representative subset of the population states. Therefore, inferences about the outcome of evolution may well apply fairly well in the medium run. It should, however, be noted that population subdivision could impact the time-scale of scrambling substantially.

Temperature has already been mentioned as a possible piece of information to be carried in $x_t$, and in general continuous variables can be included as well as discrete variables, within the same formalism. The assumptions of measurability made in the model may have stronger implications when we use continuous variables, but these are unlikely to be biologically repugnant.

The range of information possibly included in $x_t$ has been noted already, as well as the fact that fitness of an individual depends on the value of $x_t$. While this may make the whole model seem too large for practical application, the relevance of many factors to fitness will be readily accepted by biologists on an intuitive basis. If biology is complicated, then its central concept must reflect those complications, even if it has simple aspects. The model here accepts this and nevertheless shows a very general existence of the quantity `fitness': most models assume those complications down to manageable proportions, and the current model applies to the simplified model with its restrictions on $x_t$, as well as to models closer to reality.

The puzzle of the open-ended recursion of fitness and reproductive value was explicitly discussed by \citet[][pp 5--6]{Price/Smith/1972}, and the current model may be regarded as a mathematical resolution of their understandable puzzlement. Abandoning the concept of class-structure, or rather absorbing and generalising it into $x_t$, renders unuseful in this context the distinctive `zero-mean' version of fitness adopted by \citet{Fisher/1930ed1} and followed by some others \citep{Grafen/2015ftns, Grafen/2015PEC, Crewe/Gratwick/Grafen/2018}, as it depends on an individual's deviation from its class mean. Thus, pedigree fitness defined here goes beyond Fisher's own prescient and pioneering, though poorly presented, version of fitness. \cite{Price/1972ftns} explores the problems of interpretation of Fisher's fundamental theorem of natural selection and in essence arrives at the current consensus on Fisher's definition as endorsed by \citet{Edwards/1994} and \citet{Ewens/Lessard/2015}, among others, which is that the theorem is true but of doubtful biological significance. \citet{Grafen/2015ftns} articulates Fisher's approach, with mathematically explicit definitions of the terms in Fisher's full age-structured model, and a defence of its biological importance. Further work will show whether the current proposal escapes the main objections, and is more generally acceptable to biologists.

We now consider the extent to which existing population genetics models can be regarded as included in the formal scope of the propositions of Section~\ref{sec-model}. Formally, many would not, as we assume finite populations and discrete time, though no doubt infinite-population versions and continuous-time versions can be constructed. Another excluding factor is that here we deal with individuals and record their parentage of particular offspring, while most extant models deal with aggregates according to genotype and class and perhaps some population structure such as  \citet{Wright/1969}'s island model. On the other hand, there will be natural extensions of some finite population models that do describe the individual details, and the current framework would then apply. One type of model that is likely to fall immediately into scope are network models with one individual at each node.

A final technical freedom is that there is nothing to stop the state of one population, say of a parasite species, being included in the information incorporated into $x_t$ in a model of another population, perhaps a host population. Of course, then the fitnesses of the hosts would depend on the joint state of the host and parasite populations, but this is a desirable outcome.

\section{Discussion}
\label{sec-discussion}

There have been many discussions of fitness in the biological literature since \citet{Fisher/1930ed1}'s introduction of the term in a mathematical context \citep[including contributions from][]{Williams/1966, Williams/1966-AmNat, Dawkins/1982, Orr/2009, Grafen/2015ftns, Grafen/2015PEC, Crewe/Gratwick/Grafen/2018, Walsh/Lynch/2018}, but none has attempted to offer a mathematical treatment at the level of abstractness of the biological concepts involved. Here, the mathematical argument matches the very general intuition biologists have about fitness. It does so by relying almost entirely on the core property that the expected fitness of an individual in a given period equals the expectation of the sum of its share of the fitnesses of its offspring and its surviving self in the next period, and on combining that with some very formal arguments from stochastic processes. The only aspect of the model that requires articulation is indeed those `shares': genetics, ecology, and environment all remain bound up in a single variable that plays a crucial but passive role in the argument. The limitations discussed in the previous section are relatively minor.

This mathematical framework may assist in the finalisation of the formal Darwinism project \citep[][]{Grafen/1999, Grafen/2014response, Grafen/2015ftns, Batty/Crewe/Grafen/Gratwick/2014, Crewe/Gratwick/Grafen/2018}, and more widely it may provide a basis for more mathematicians and mathematical biologists to collaborate with biologists in studying arguments about fitness.

W.D.\@ Hamilton (1936--2000) developed ideas about fitness in mathematical models in his doctorate, and his account of inclusive fitness was given for the most part in terms of individuals, in keeping with biologists' liking for discussing how an individual does or could maximise its fitness; he particularised to genotype-specificity only when necessary to perform gene frequency calculations. His two main (`generalized unrigorous') principles of social behaviour were framed in terms of individuals. Hamilton's doctoral supervisors were John Hajnal (1926--2008), whose paper on weak ergodicity \citep{Hajnal/1958} is used above, and Cedric Smith (1917--2002), whose joint puzzlement with George Price (1922--1975) about how to define fitness was discussed earlier \citep{Price/Smith/1972}. Although none survives to appreciate this confluence of ideas, it is an obvious goal to continue by linking the new pedigree definition of fitness to the covariance equation of \citet{Price/1970, Price/1972}, to \citet{Fisher/1930ed1}'s fundamental theorem of natural selection, and to \citet{Hamilton/1964}'s inclusive fitness. The individual focus offered by the new pedigree approach is likely to play an important role in these extensions.

This paper offers biologists a mathematical interpretation of their intuitive concept of fitness, but further work is needed to help biologists decide whether to adopt and endorse this formalisation.

\section*{Declarations}

No funding was received for conducting this study. The authors have no relevant financial or non-financial interests to disclose. There is no data associated with this paper.



\end{document}